\documentclass[twocolumn,twocolappendix]{aastex631}
\usepackage{amsmath,booktabs}
\providecommand{\uat}[2]{\href{https://astrothesaurus.org/uat/#2}{#1 (#2)}}

\shorttitle{A Massive Neutron Star Candidate in Gaia DR4}
\shortauthors{Zhang et al.}

\begin{document}

\title{A Massive Neutron Star Candidate in an Eccentric Binary Revealed by Gaia DR4}

\email{zlwang@pmo.ac.cn, fenglei@pmo.ac.cn, yzfan@pmo.ac.cn}

\author[0009-0003-4012-1149]{Bo Zhang}
\affiliation{Key Laboratory of Dark Matter and Space Astronomy, Purple Mountain Observatory, Chinese Academy of Sciences, Nanjing 210033, People's Republic of China}
\affiliation{School of Astronomy and Space Science, University of Science and Technology of China, Hefei, Anhui 230026, People's Republic of China}

\author[0009-0001-9956-6375]{Zheng-Long Wang}
\affiliation{Key Laboratory of Dark Matter and Space Astronomy, Purple Mountain Observatory, Chinese Academy of Sciences, Nanjing 210033, People's Republic of China}
\affiliation{School of Astronomy and Space Science, University of Science and Technology of China, Hefei, Anhui 230026, People's Republic of China}

\author[0000-0003-2963-5336]{Lei Feng}
\affiliation{Key Laboratory of Dark Matter and Space Astronomy, Purple Mountain Observatory, Chinese Academy of Sciences, Nanjing 210033, People's Republic of China}
\affiliation{School of Astronomy and Space Science, University of Science and Technology of China, Hefei, Anhui 230026, People's Republic of China}

\author[0000-0002-8966-6911]{Yi-Zhong Fan}
\affiliation{Key Laboratory of Dark Matter and Space Astronomy, Purple Mountain Observatory, Chinese Academy of Sciences, Nanjing 210033, People's Republic of China}
\affiliation{School of Astronomy and Space Science, University of Science and Technology of China, Hefei, Anhui 230026, People's Republic of China}

\begin{abstract}
Mass measurements of massive neutron stars constrain the dense-matter equation of state and inform their formation and evolution. Using Gaia DR4 non-single-star orbital solutions, we identify a massive neutron star candidate in the compact, eccentric binary Gaia DR4 870745967190617344 (G8707). Joint analysis of Gaia epoch astrometry, radial velocities, LAMOST spectroscopy, and broadband photometry reveals a star of mass $0.918^{+0.034}_{-0.022}\,M_\odot$ near the main-sequence turnoff. Assuming negligible companion light, we infer a dynamical companion mass of $2.217^{+0.189}_{-0.155}\,M_\odot$, an orbital period of $192.13^{+0.36}_{-0.35}$\,days, and an eccentricity of $0.562^{+0.063}_{-0.064}$. Model comparisons strongly favor a dark companion, while the short outer orbital period poses evolutionary challenges for a close double-white-dwarf interpretation. G8707 stands out among reported Gaia neutron star candidates for its combination of high companion mass and a compact, eccentric orbit. If confirmed to host a neutron star, G8707 would offer a valuable opportunity to investigate massive neutron star birth masses and the survival of low-mass stellar companions through progenitor evolution and core collapse.
\end{abstract}


\section{Introduction}
\label{sec:introduction}

Mass measurements of massive neutron stars constrain the equation of state (EOS) of matter at supranuclear densities and the maximum stable neutron star mass \citep{Golomb2025,Chatziioannou2025}. Several neutron stars with masses above $2\,M_\odot$ are known, including the millisecond pulsar PSR J0952$-$0607 with a reported mass of $2.35\pm0.11\,M_\odot$ \citep{Linares2018,Fonseca2021,Romani2022,Romani2025}. Gravitational-wave and binary pulsar observations have also revealed compact objects in the putative lower mass gap \citep{Abbott2020,Barr2024,Abac2024}. A larger sample can constrain the EOS and clarify the mass distribution, formation, and evolution of neutron stars and black holes. Some massive neutron stars have gained mass through accretion in binaries, so their present masses need not reflect their birth masses. In this respect, massive neutron stars in detached binaries provide a complementary population for investigating neutron star birth masses, core-collapse supernovae, and the compact-object mass distribution.

Gaia precision astrometry enables the detection of dormant compact objects through orbital motion. Gaia DR3 non-single-star orbital solutions have revealed dormant black holes and a population of neutron star candidates \citep{Shahaf2023,ElBadry2023,ElBadry2024,ElBadry2024NS1,GaiaBH3_2024}. Gaia DR4 extends the baseline to 66 months and provides epoch astrometry and radial velocities, expanding the sample of dormant compact-object candidates \citep{GaiaDR4Overview2026,GaiaDR4BH,Zhao2026a,Shahaf2026}. Joint Gaia DR4 and radio very long baseline interferometry astrometry also demonstrates the potential for dynamical neutron star mass measurements \citep{Li2026B1259}. Recently, \citet{Shui2026} found a paucity of compact companions at $\sim2.3$--$6.4\,M_\odot$ in binaries with main-sequence visible stars. To mitigate uncertainties in stellar masses and companion light, some searches focus on main-sequence stars, potentially overlooking systems with evolved visible stars. Compact-object candidates in red giant binaries illustrate the value of extending searches for massive neutron stars and low-mass black holes to other evolutionary stages \citep{Wang2024,Zhao2026b}.

We extend the astrometric mass-ratio function (AMRF) search to binaries with visible stars at different evolutionary stages and identify a massive neutron star candidate, Gaia DR4 870745967190617344 (G8707).\footnote{In the final stage of the preparation of this manuscript, \citet{Kumar2026} also reported G8707 as a dark-companion candidate in a preprint posted on Zenodo.} Joint analysis of Gaia DR4 epoch astrometry, radial velocities, LAMOST spectroscopy, and broadband photometry reveals a $\simeq0.92\,M_\odot$ star near the main-sequence turnoff and a companion with a dynamical mass of $2.22^{+0.19}_{-0.16}\,M_\odot$, assuming negligible companion light. Epoch astrometry and primary mass constraints alone support a high companion mass. Unlike previously reported long-period massive neutron star candidates, G8707 has a period of only $\simeq192$\,days, an eccentricity of 0.56, and a relative semimajor axis below 1\,AU. Its high companion mass and compact, eccentric orbit extend the observed parameter space and impose stringent evolutionary constraints on alternatives such as unresolved hierarchical multiples. If the companion is a single neutron star, G8707 offers a probe of massive neutron star birth masses, formation, and survival in tight binaries with low-mass stellar companions.

\section{Target Selection and Observations}
\label{sec:selection}

From the main and supplementary Gaia DR4 non-single-star (NSS) two-body orbit tables, we select binaries with \texttt{Orbital} or \texttt{AstroSpectroSB1} solutions, $P_{\rm orb}<4000$\,days, and $G<15$\,mag, regardless of the primary's evolutionary stage. We identify potential compact companions using the AMRF \citep{Shahaf2019,Shahaf2023,Shahaf2026},
\begin{equation}
\begin{aligned}
\mathcal{A}&=\frac{a_0}{\varpi}
\left(\frac{M_1}{M_\odot}\right)^{-1/3}
\left(\frac{P_{\rm orb}}{\mathrm{yr}}\right)^{-2/3}\\
&=\frac{|q-S|}{(1+q)^{2/3}(1+S)},
\end{aligned}
\label{eq:amrf}
\end{equation}
where $a_0$ is the angular photocenter semimajor axis, $\varpi$ the zero-point-corrected orbital parallax, and $M_1$ the visible primary mass (from Gaia NSS for the initial selection). The mass and $G$-band flux ratios are $q=M_2/M_1$ and $S=F_2/F_1$, respectively.

In the classification of \citet{Shahaf2019}, Class III systems have AMRF values exceeding the theoretical upper limits for a single main-sequence companion and an unresolved pair of main-sequence stars, and may therefore harbor compact companions. To account for the primary's evolutionary stage \citep{Janssens2023}, we use MIST v1.2 stellar evolution models \citep{Dotter2016,Choi2016} to calculate both limits from the primary mass and the extinction-corrected absolute $G$-band magnitude of the system, adopting the larger value as the Class III boundary. Monte Carlo sampling propagates primary mass and orbital uncertainties, including orbital covariances. We require an AMRF at least $2\sigma$ above the boundary and available epoch radial velocities (RVs), and exclude known eclipsing binaries. After joint astrometric and RV fits and primary mass checks, only G8707 has a reliable primary mass constraint and a median posterior companion mass above $2\,M_\odot$ under the dark-companion assumption.

G8707 has a purely astrometric orbital solution in the Gaia DR4 NSS catalog. Using Gaia archive data validity flags, we retain 418 along-scan (AL) CCD measurements from 50 transits and nine RV epochs. We also identify a low-resolution spectrum in LAMOST DR12 (ObsID: 92110141; $R\sim1800$) and adopt the calibrated RV of $-32.43\pm5.89\,\mathrm{km\,s^{-1}}$ from the DR9 value-added catalog of \citet{Zhang2026}, extending the RV baseline to before the Gaia observations.

To constrain the primary's mass and evolutionary state and test luminous companion contributions, we use the effective temperature, surface gravity, and iron abundance from the LAMOST Stellar Parameter Pipeline (LASP), Gaia XP standardized synthetic $BVRI$ magnitudes \citep{Bellazzini2026}, and 2MASS $JHK_s$ magnitudes \citep{Skrutskie2006}.

\section{Properties of the Luminous Star}
\label{sec:luminous}

\begin{figure*}[t]
\centering
\includegraphics[width=\textwidth]{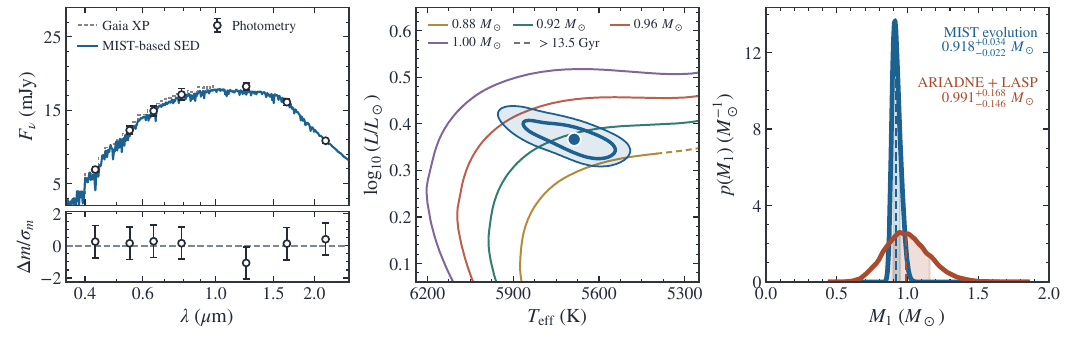}
\caption{Physical properties and mass constraints of the visible primary in G8707. Left: observed spectral energy distribution (SED) and model prediction. Open circles show the seven-band photometry, the gray dashed line shows the binned Gaia XP spectrum, and the blue line shows the continuum constructed from the MIST posterior samples and PHOENIX atmosphere models using an extinction curve with $R_V=3.1$ \citep{Gordon2023}. The lower panel shows the observed-minus-model magnitude residuals normalized by the effective photometric uncertainties. Middle: MIST posterior in the Hertzsprung--Russell diagram, with contours enclosing 68\% and 95\% of the posterior probability. Gray curves show stellar evolutionary tracks for different initial masses at $[\mathrm{Fe/H}]_{\rm init}=-0.25$; portions older than 13.5\,Gyr are dashed. Right: posterior distributions of the primary mass inferred from MIST evolutionary models and from the ARIADNE radius and LASP surface gravity.}
\label{fig:g8707-stellar}
\end{figure*}

Assuming negligible companion light, we constrain the primary mass and evolutionary state using stellar evolution models, broadband photometry, spectroscopic metallicity, and Gaia astrometry, and cross-check its mass using radius and spectroscopic surface gravity. Section~\ref{sec:companion-nature} examines how luminous companions affect the stellar and orbital parameters.

The left panel of Figure~\ref{fig:g8707-stellar} shows the spectral energy distribution (SED), including Gaia XP synthetic magnitudes obtained with GaiaXPy \citep{GaiaCollaboration2023Photometry}. Following \citet{ElBadry2024}, we restrict the single-star fit to seven optical and near-infrared bands spanning $0.4$--$2.2\,\mu\mathrm{m}$ to minimize contamination from a potential hot white dwarf's ultraviolet emission.

We fit the primary SED with nonrotating, solar-scaled MIST v1.2 isochrones \citep{Choi2016}. Age, initial metallicity, and equivalent evolutionary phase (EEP) specify the current mass, luminosity, effective temperature, surface gravity, and surface metallicity. At distance $d$ and extinction $A_V$, the MIST bolometric correction tables predict the apparent magnitude in band $b$,
\begin{equation*}
\begin{aligned}
m_b^{\rm mod}={}&4.74-2.5\log_{10}\left(\frac{L_1}{L_\odot}\right)\\
&+5\log_{10}\left(\frac{d}{10\,\mathrm{pc}}\right)\\
&-BC_b(T_{\rm eff},\log g,[\mathrm{Fe/H}]_{\rm surf},A_V).
\end{aligned}
\end{equation*}
Here $BC_b$ includes band-dependent extinction. Using the three-dimensional dust map of \citet{Wang2025} near the target distance and $A_V=3.1E(B-V)$, we adopt a Gaussian $A_V$ prior with mean 0.139\,mag and standard deviation 0.072\,mag, truncated to $0\leq A_V\leq1.2$\,mag. Gaia epoch astrometry constrains the distance (Section~\ref{sec:joint}).

We vary the initial metallicity and constrain the predicted current surface iron abundance with the LAMOST DR12 LASP \citep{Luo2015} measurement $[\mathrm{Fe/H}]=-0.283\pm0.041$\,dex. The joint photometric and spectroscopic iron-abundance likelihood is
\begin{equation}
\begin{aligned}
-2\ln\mathcal L_\star={}&
\Delta\boldsymbol m^{\mathsf T}C_m^{-1}\Delta\boldsymbol m\\
&+\frac{\Delta[\mathrm{Fe/H}]^2}{\sigma_{\rm Fe}^2}
+\mathrm{const.},
\end{aligned}
\label{eq:g8707-stellar-like}
\end{equation}
Here $\Delta\boldsymbol m$ is the vector of observed-minus-model magnitudes in the seven bands, $\Delta[\mathrm{Fe/H}]$ is the difference between the observed iron abundance and the predicted surface iron abundance, and $\sigma_{\rm Fe}$ is the LASP catalog uncertainty. The photometric covariance matrix $C_m$ retains the XP synthetic magnitude covariances, with variances of $(0.05\,\mathrm{mag})^2$ and $(0.02\,\mathrm{mag})^2$ added to the diagonal elements for the optical and near-infrared bands, respectively. The former allows for calibration uncertainties and synthetic/model passband differences; the latter is comparable to the absolute 2MASS flux calibration uncertainty \citep{Bellazzini2026,Cohen2003}.

The single-star model reproduces the optical and near-infrared photometry of G8707 well, with magnitude residuals within $1.1\sigma$ in all seven bands (Figure~\ref{fig:g8707-stellar}, left panel). Including the LAMOST RV, the joint posterior yields $T_{\rm eff}=5687^{+124}_{-83}$\,K and $\log g=4.009^{+0.031}_{-0.022}$ (cgs), in excellent agreement with the LASP measurements of $5691\pm47$\,K and $4.041\pm0.067$ (cgs). Neither the spectroscopic temperature nor the surface gravity enters the evolutionary fit. Their agreement with the model predictions thus provides an important cross-check on the inferred primary properties and mass. Despite its near-solar effective temperature, the primary is considerably more luminous, with $2.33^{+0.15}_{-0.11}\,L_\odot$ and a radius of $1.569^{+0.031}_{-0.031}\,R_\odot$. The middle panel of Figure~\ref{fig:g8707-stellar} compares its position in the Hertzsprung--Russell diagram with MIST tracks of different initial masses. Its large radius, low surface gravity, and position consistently indicate an old G-type star near the main-sequence turnoff. Marginalizing over metallicity, distance, extinction, and other parameters, we obtain the current primary mass and age,
\begin{equation}
\begin{aligned}
M_1&=0.918^{+0.034}_{-0.022}\,M_\odot,\\
\tau&=11.44^{+0.97}_{-1.39}\,\mathrm{Gyr}.
\end{aligned}
\label{eq:primary-mass-age}
\end{equation}

We also estimate the primary mass from its spectroscopic surface gravity and radius, independently of evolutionary tracks. For atmospheric parameters $\boldsymbol{\phi}=(T_{\rm eff},\log g,[\mathrm{Fe/H}])$ and extinction $A_V$, the model flux in band $b$ is
\begin{equation}
f_b^{\rm mod}=\left(\frac{R_1}{d}\right)^2
F_b^{\rm surf}(\boldsymbol{\phi},A_V),
\label{eq:sed-flux}
\end{equation}
where $F_b^{\rm surf}$ is the extinction-attenuated model surface flux integrated over the passband response. The SED normalization constrains the angular radius $R_1/d$, and the parallax sets the physical radius.

We fit the same seven-band photometry with ARIADNE \citep{VinesJenkins2022}, using the LASP effective temperature, surface gravity, and iron abundance as atmospheric priors and the zero-point-corrected Gaia DR4 catalog parallax $\varpi=1.20638\pm0.01569$\,mas to constrain the distance. Bayesian-evidence weighting of the PHOENIX, BT-Settl, and Castelli--Kurucz atmosphere posteriors yields a radius, $R_{1,\rm SED}=1.564^{+0.038}_{-0.038}\,R_\odot$, consistent with the MIST radius. Calculating the spectroscopic mass for each joint posterior sample gives
\begin{equation}
M_{1,\rm spec}=\frac{gR_1^2}{G}
=0.991^{+0.168}_{-0.146}\,M_\odot.
\label{eq:spectroscopic-mass}
\end{equation}
The evolutionary and spectroscopic mass posteriors are consistent (Figure~\ref{fig:g8707-stellar}, right panel). The latter is substantially broader, mainly because of the uncertainty in the spectroscopic surface gravity. Because this estimate does not rely on stellar evolutionary tracks, the agreement provides a useful cross-check on the MIST mass. For the subsequent dynamical analysis, we adopt the evolutionary mass constraint.

\section{Joint Orbital Analysis}
\label{sec:joint}

The dynamical companion mass requires the period and physical semimajor axis of the primary's orbit about the barycenter. We jointly fit Gaia DR4 epoch astrometry and RVs, adding LAMOST to refine the orbital constraints.

\subsection{Joint Orbital Fit}
\label{sec:orbital-fit}

We first fit Gaia DR4 epoch astrometry and nine valid Gaia RVs, then add the LAMOST RV to assess its impact on the orbital parameters and companion mass. Inverse-variance averaging of the 418 valid AL CCD measurements within individual transits yields 50 transit measurements. For the AL position $\eta_j$ of transit $j$, the effective measurement variance is
\begin{equation}
\sigma_{\eta,j}^2=
\left(\sum_{c\in j}\sigma_{{\rm CCD},jc}^{-2}\right)^{-1}
+\sigma_{\rm jit}^2,
\label{eq:al-variance}
\end{equation}
Here $\sigma_{{\rm CCD},jc}$ is the AL measurement uncertainty of valid CCD measurement $c$ in transit $j$, and the sum extends over all valid CCD measurements in that transit. The astrometric jitter $\sigma_{\rm jit}=0.01995\,\mathrm{mas}$ is taken from the Gaia NSS solution for this source. We add this term in quadrature to the transit-averaged uncertainty and assume that errors are independent between transits.

The apparent motion of G8707 combines barycentric proper motion, annual parallax, and the photocenter orbit about the barycenter. Gaia measures its projection along each transit's scan direction. The predicted AL position in transit $j$ is
\begin{equation}
\begin{aligned}
\eta_j^{\rm mod}={}&\hat{\boldsymbol s}_j\cdot
\left[\boldsymbol x_0+\boldsymbol\mu(t_j-t_0)
+\boldsymbol o(t_j)\right]\\
&+F_j\varpi,
\end{aligned}
\label{eq:al-model}
\end{equation}
where $\boldsymbol x_0$ and $\boldsymbol\mu$ are the barycenter position at reference epoch $t_0$ and proper motion, $\boldsymbol o(t_j)$ the projected photocenter displacement from the barycenter, $\hat{\boldsymbol s}_j$ and $F_j$ the scan-direction unit vector and AL parallax factor for transit $j$, and $\varpi$ the system parallax. We adopt the source-specific Gaia DR4 parallax zero point $Z_\varpi=-0.06246\,\mathrm{mas}$ and correct the AL measurements before fitting: $\eta_j=\eta_j^{\rm raw}-F_jZ_\varpi$.

For negligible companion flux in Gaia $G$, the photocenter traces the primary's barycentric orbit, with physical semimajor axis $a_1/\mathrm{AU}=a_0/\varpi$. The primary RV is
\begin{equation}
\begin{aligned}
v^{\rm mod}(t)
&=\gamma+K_1\left[\cos\bigl(\nu(t)+\omega\bigr)+e\cos\omega\right],\\
K_1&=\frac{2\pi a_1\sin i}{P\sqrt{1-e^2}},
\end{aligned}
\label{eq:rv-model}
\end{equation}
where $\gamma$ is the systemic RV, $K_1$ the primary RV semiamplitude, $\nu(t)$ the true anomaly, and $P$, $e$, $i$, and $\omega$ the orbital period, eccentricity, inclination, and primary's argument of periastron. The LAMOST RV zero point is calibrated against Gaia RVS and APOGEE \citep{Zhang2026}, so we adopt a common $\gamma$ for both RV data sets.

Assuming independent Gaussian errors for the epoch measurements, the joint likelihood for the astrometry and RVs is
\begin{equation}
\begin{aligned}
-2\ln\mathcal L_{\rm orb}={}&
\sum_j\frac{(\eta_j-\eta_j^{\rm mod})^2}{\sigma_{\eta,j}^2}\\
&+\sum_k\frac{(v_k-v_k^{\rm mod})^2}{\sigma_{v,k}^2}
+\mathrm{const.}
\end{aligned}
\label{eq:likelihoods_orb}
\end{equation}
Parallax sets both the primary's absolute luminosity and the physical orbital scale. To retain the resulting primary mass--orbital parameter correlations, we combine the orbital likelihood in Equation~\eqref{eq:likelihoods_orb} with the stellar likelihood in Equation~\eqref{eq:g8707-stellar-like} (Section~\ref{sec:luminous}),
\begin{equation}
\mathcal L_{\rm data}=\mathcal L_{\rm orb}\mathcal L_\star,
\label{eq:joint-likelihood}
\end{equation}
using the same parallax in both likelihoods. The Gaia catalog parallax is used only for the ARIADNE cross-check, not as an additional constraint in the joint fit.

We sample the joint posterior with \texttt{emcee} \citep{ForemanMackey2013}. We solve for the five linear parameters (reference position, proper motion, and systemic velocity) by weighted least squares at each step, propagating the conditional uncertainty in systemic velocity. We adopt a uniform $a_0$ prior of 0.05--4.00\,mas and an upper stellar age limit of 13\,Gyr. Each fit uses 48 walkers for 20,000 steps, discarding the first 5,000. For each posterior sample, we obtain $M_1$ from the corresponding MIST model and convert $a_0$ to $a_1$ using the parallax of the same sample. The companion mass is then obtained from the Keplerian mass function,
\begin{equation}
\frac{(M_2/M_\odot)^3}{[(M_1+M_2)/M_\odot]^2}
=\frac{(a_1/\mathrm{AU})^3}{(P/\mathrm{yr})^2}.
\label{eq:a_1}
\end{equation}
The resulting companion mass posterior incorporates uncertainties in the primary mass, parallax, and orbital parameters, as well as their correlations.

\begin{figure*}[t]
\centering
\includegraphics[width=\textwidth]{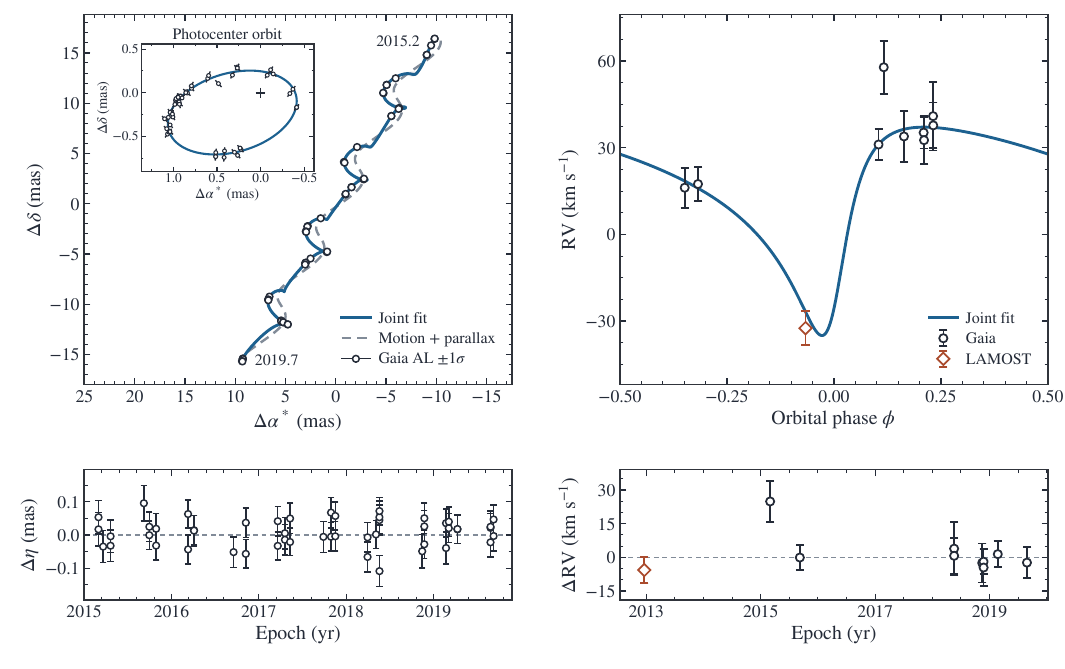}
\caption{Joint fit of the dark-companion model including the LAMOST RV. 
\textit{Upper left:} Apparent motion on the sky, including proper motion, parallax, and orbital motion, with east to the left. The solid blue line shows the joint fit, and the dashed gray line shows proper motion and parallax alone. The faint gray lines represent 64 draws from the joint posterior. The Gaia AL points are constructed by adding the observed-minus-model residuals along the scan directions to the predicted positions, with short line segments indicating the $1\sigma$ uncertainties along those directions. The inset shows the photocenter orbit after removal of proper motion and parallax, with the cross marking the system barycenter.
\textit{Upper right:} Phase-folded RV curve for the same orbit, with the solid blue line showing the joint fit, black open circles denoting Gaia measurements, and an orange diamond denoting the LAMOST measurement.
\textit{Bottom:} AL residuals $\Delta\eta$ and RV residuals $\Delta\mathrm{RV}$ as functions of observation epoch. The dashed gray lines indicate zero residuals.}
\label{fig:g8707-orbit}
\end{figure*}

\begin{table}[t]
\centering
\caption{Stellar and Orbital Parameters of G8707 under the Dark-companion Model}
\label{tab:g8707-parameters}
\footnotesize
\setlength{\tabcolsep}{2.5pt}
\begin{tabular*}{\columnwidth}{@{\extracolsep{\fill}}lcc@{}}
\toprule
Parameter & \shortstack{Gaia astrometry\\+ Gaia RV} & \shortstack{Including\\LAMOST RV}\\
\midrule
\multicolumn{3}{@{}l}{\textit{Stellar parameters}}\\
$M_1$ ($M_\odot$) & $0.918^{+0.034}_{-0.022}$ & $0.918^{+0.034}_{-0.022}$\\
$R_1$ ($R_\odot$) & $1.559^{+0.031}_{-0.032}$ & $1.569^{+0.031}_{-0.031}$\\
$T_{\rm eff}$ (K) & $5694^{+124}_{-84}$ & $5687^{+124}_{-83}$\\
$\log g$ (cgs) & $4.015^{+0.031}_{-0.023}$ & $4.009^{+0.031}_{-0.022}$\\
$[\mathrm{Fe/H}]_{\rm surf}$ (dex) & $-0.276^{+0.041}_{-0.040}$ & $-0.277^{+0.040}_{-0.040}$\\
$A_V$ (mag) & $0.186^{+0.074}_{-0.062}$ & $0.182^{+0.076}_{-0.062}$\\
Age (Gyr) & $11.45^{+0.98}_{-1.40}$ & $11.44^{+0.97}_{-1.39}$\\
\addlinespace[2pt]
\multicolumn{3}{@{}l}{\textit{Orbital parameters}}\\
$M_2$ ($M_\odot$) & $2.146^{+0.219}_{-0.181}$ & $2.217^{+0.189}_{-0.155}$\\
$P$ (days) & $191.02^{+0.54}_{-0.46}$ & $192.13^{+0.36}_{-0.35}$\\
$T_{\rm peri}-2457900$ (days) & $122.19^{+1.23}_{-1.12}$ & $121.88^{+1.67}_{-1.56}$\\
$e$ & $0.678^{+0.050}_{-0.066}$ & $0.562^{+0.063}_{-0.064}$\\
$i$ (deg) & $42.3^{+4.6}_{-5.0}$ & $50.9^{+2.5}_{-2.5}$\\
$\omega$ (deg) & $228.8^{+6.8}_{-6.4}$ & $222.5^{+4.8}_{-4.9}$\\
$\Omega$ (deg) & $85.8^{+7.7}_{-8.2}$ & $95.6^{+4.4}_{-5.3}$\\
$a_0$ (mas) & $0.796^{+0.037}_{-0.033}$ & $0.809^{+0.031}_{-0.026}$\\
$\varpi$ (mas) & $1.207^{+0.015}_{-0.015}$ & $1.200^{+0.015}_{-0.015}$\\
$K_1$ ($\mathrm{km\,s^{-1}}$) & $34.0^{+4.1}_{-3.7}$ & $35.7^{+3.1}_{-2.3}$\\
$\gamma$ ($\mathrm{km\,s^{-1}}$) & $19.3^{+2.8}_{-2.8}$ & $16.4^{+2.4}_{-2.4}$\\
\bottomrule
\end{tabular*}
\par\smallskip
\parbox{\columnwidth}{\footnotesize \textit{Note.} Values are posterior medians, with the upper and lower uncertainties given by the offsets of the 84th and 16th percentiles from the median, respectively. Both fits use the same photometry and LASP iron-abundance constraint. $T_{\rm peri}$ is in $\mathrm{BJD}_{\rm TCB}$, and $\Omega$ is measured east of north.}
\end{table}

\subsection{Orbital Solution and Companion Mass}
\label{sec:orbital-solution}

Figure~\ref{fig:g8707-orbit} shows the joint orbit including LAMOST, and Table~\ref{tab:g8707-parameters} lists the stellar and orbital parameters from both fits. The fiducial solution gives $P=192.13^{+0.36}_{-0.35}$\,days, $e=0.562^{+0.063}_{-0.064}$, and $i=50.9^{+2.5}_{-2.5}$\,deg. The rms AL residual is 0.041\,mas; the LAMOST RV residual of $-5.6\,\mathrm{km\,s^{-1}}$ is comparable to its uncertainty.

The single LAMOST RV provides an important additional constraint: it samples orbital phase $\phi\simeq-0.07$ relative to periastron, near the minimum of the RV curve, outside the phase coverage of the nine Gaia RVs (Figure~\ref{fig:g8707-orbit}, upper right). It also precedes the earliest Gaia RV by about 2.2\,yr, extending the observational baseline. Including this measurement increases the period by about 1.1\,days, decreases eccentricity from 0.678 to 0.562, and increases inclination from $42.3^\circ$ to $50.9^\circ$, improving the period and inclination constraints (Table~\ref{tab:g8707-parameters}). Appendix~\ref{app:posterior} shows correlations among period, eccentricity, and inclination. Although these parameters change substantially with the additional RV constraint, the posteriors of the photocenter semimajor axis $a_0$, parallax $\varpi$, and stellar evolutionary parameters continue to overlap substantially.

These changes in orbital geometry do not translate directly into a comparable shift in companion mass. At fixed primary mass, the companion mass depends on the physical semimajor axis of the primary's orbit and the period (Equation~\eqref{eq:a_1}), rather than on eccentricity or inclination explicitly. Adding LAMOST changes $a_1$ from $0.660^{+0.034}_{-0.030}$\,AU to $0.674^{+0.029}_{-0.025}$\,AU, while the period changes by less than 1\% and the primary masses remain nearly identical. The corresponding dynamical companion masses are
\begin{equation}
\begin{aligned}
M_2&=2.146^{+0.219}_{-0.181}\,M_\odot
&&\text{(Gaia)},\\
M_2&=2.217^{+0.189}_{-0.155}\,M_\odot
&&\text{(Gaia + LAMOST RV)}.
\end{aligned}
\label{eq:companion-mass-results}
\end{equation}
The median masses differ by only about 3\%, well within their statistical uncertainties. We adopt the solution including LAMOST as fiducial. Its joint posterior gives the relative semimajor axis $a_{\rm rel}=0.954^{+0.019}_{-0.016}\,\mathrm{AU}$ and periastron separation $r_{\rm peri}=a_{\rm rel}(1-e)=0.417^{+0.058}_{-0.056}\,\mathrm{AU}$.

A fit without RVs, Gaia RV leave-one-out tests, and astrometric bootstrap resampling further test the mass estimate (Appendix~\ref{app:robustness}). Across these different fitting approaches, the median companion masses span $2.08$--$2.25\,M_\odot$, with substantially overlapping intervals. The high mass thus persists under the dark-companion assumption across different observational constraints.

\section{Nature of the Unseen Companion}
\label{sec:companion-nature}

\subsection{Companion Models Including Main-sequence Stars}
\label{sec:luminous-companions}

If the companion contributes appreciable light, the photocenter orbit measured by Gaia no longer coincides with the visible primary's orbit about the system barycenter. The dynamical mass inferred under the dark-companion assumption cannot therefore be adopted directly: both the mass and light of the companion must be considered. Defining the companion mass fraction $B=M_2/(M_1+M_2)$ and $G$-band flux fraction $\beta_G=F_{G,2}/(F_{G,1}+F_{G,2})$, the signed angular semimajor axis for AL predictions is
\begin{equation}
\frac{a_{0,\rm sgn}}{\mathrm{mas}}=
\frac{\varpi}{\mathrm{mas}}
\frac{a_{\rm rel}}{\mathrm{AU}}(B-\beta_G).
\label{eq:g8707-photocentre}
\end{equation}
When $\beta_G>B$, the position vectors of the photocenter and visible primary relative to the barycenter point in opposite directions.

For main-sequence (MS) companion models, we compare summed component fluxes in each passband with the system photometry. We predict the photocenter orbit from the component masses and $G$-band fluxes, assuming that the observed RVs trace the visible primary. The MS components share age and initial iron abundance, with masses and luminosities from the same MIST grid and $G$-band fluxes from its Gaia bolometric corrections. We test a single MS companion, an unresolved pair or triple of MS stars, and an unresolved white dwarf (WD) plus MS star with the WD mass fixed at $1.30\,M_\odot$. This mass lies near the high-mass end of the observed WD distribution \citep{Kilic2021} and reduces the light from the MS component at a given total companion mass, making the test conservative. We assume zero WD flux in the fitted passbands and jointly refit the primary, companion, and outer orbital parameters for each model.

We compare the models using the Bayesian information criterion (BIC),
\begin{equation}
\mathrm{BIC}=-2\ln\mathcal L_{\rm data,max}+k\ln n,
\label{eq:bic}
\end{equation}
where $\mathcal L_{\rm data,max}$ is the maximum observational likelihood excluding priors, $k$ counts all free parameters (including the five analytically solved parameters), and $n$ counts measurements. Without LAMOST, $n=50+9+7+1=67$ (Gaia astrometry, Gaia RVs, seven-band photometry, and spectroscopic iron abundance); with LAMOST, $n=68$. Table~\ref{tab:g8707-bic} gives $\Delta\mathrm{BIC}$ relative to the dark model for each data combination.

The substantially larger BIC values for one, two, or three MS stars indicate difficulty reproducing both the observed orbit and photometry. Of the luminous alternatives tested, the WD+MS model is the closest competitor to the dark-companion model, but its $\Delta\mathrm{BIC}$ remains 8.27 and 12.88 without and with LAMOST, respectively. The maximum-likelihood solution with LAMOST gives a total companion mass of about $1.84\,M_\odot$, including an MS star of about $0.54\,M_\odot$. These masses follow from refitting the system with companion light, rather than partitioning the mass inferred under the dark-companion assumption. Both data combinations therefore favor a dark companion over the luminous configurations considered here.

\begin{table}[t]
\centering
\caption{BIC Differences Relative to the Dark-companion Model}
\label{tab:g8707-bic}
\footnotesize
\setlength{\tabcolsep}{2.5pt}
\begin{tabular*}{\columnwidth}{@{\extracolsep{\fill}}lccc@{}}
\toprule
Model & $k$ & \shortstack{Gaia astrometry\\+ Gaia RV} & \shortstack{Including\\LAMOST RV}\\
\midrule
Dark companion & 17 & 0.00 & 0.00\\
One MS star & 17 & 457.91 & 544.75\\
Two MS stars & 18 & 117.50 & 179.78\\
Three MS stars & 19 & 47.14 & 68.00\\
WD + MS star & 17 & 8.27 & 12.88\\
\bottomrule
\end{tabular*}
\par\smallskip
\parbox{\columnwidth}{\footnotesize \textit{Note.} The WD mass is fixed at $1.30\,M_\odot$. Each column uses the dark-companion model for the same data combination as its reference.}
\end{table}

\subsection{Compact Companion Scenarios}
\label{sec:compact-companions}

If the unseen companion consists of a close pair of WDs with negligible light, the astrometry and RVs primarily constrain the total mass of the inner binary. Two WDs of about $1.11\,M_\odot$ each could account for the dynamical mass of G8707, an observational degeneracy discussed for other Gaia neutron star candidates \citep{ElBadry2024NS1}. In the limit of a sufficiently compact inner orbit, the preference for a dark companion does not distinguish this configuration from a single compact object; evolutionary considerations offer a further test.

The compact outer orbit of G8707 poses a serious evolutionary challenge to the double-WD scenario. In the triple-star simulations of \citet{Shariat2023} (their Figure~6), the smallest outer semimajor axis among surviving triples containing double WDs is about 17\,AU, far larger than G8707's 0.95\,AU. Assuming slow, isotropic mass loss and no participation of the tertiary in the inner binary interactions, the outer orbit must have been even tighter before the formation of the WDs. Following the Gaia NS1 double-WD analysis \citep{ElBadry2024NS1}, we evolve inner binaries using COSMIC/BSE \citep{Breivik2020,Hurley2002}. We explore initial primary masses of $4$--$9\,M_\odot$, mass ratios of 0.35--1.0, inner periods of 0.45--20\,days, and varied metallicities, mass-transfer efficiencies, and common-envelope efficiencies, for a total of 14,784 models. Of these, 131 initially detached binaries ultimately form double WDs with total masses within the 68\% companion mass posterior interval. However, even adopting a circular, coplanar retrograde outer orbit favorable for hierarchical stability, we find no model satisfying the Mardling--Aarseth criterion \citep{MardlingAarseth2001} at every recorded evolutionary step. The same conclusion holds when using the orbital solution without the LAMOST RV. Under these prescriptions, forming a massive double WD while retaining such a tight outer orbit is difficult.

If the unseen companion of G8707 is a single neutron star, its dynamical mass of $2.217^{+0.189}_{-0.155}\,M_\odot$ is close to current multimessenger estimates of the maximum gravitational mass of a nonrotating neutron star ($M_{\rm TOV}$) \citep{Shao:2019ioq,Fan:2020hwe,Fan:2023spm}. If the neutron star is slowly rotating, its mass measurement would provide an independent lower bound on $M_{\rm TOV}$ and thereby constrain the equation of state of dense matter. To explore possible formation pathways for G8707, we follow the analysis of supernova orbital dynamics presented by \citet{ElBadry2024NS1}. Assuming a circular pre-supernova orbit and negligible subsequent mass exchange or orbital evolution, instantaneous symmetric mass loss without a natal kick implies a pre-supernova stellar mass of $3.96^{+0.47}_{-0.37}\,M_\odot$ for the observed orbit. Such progenitors typically yield lower-mass neutron stars in the W18 core-collapse models \citep{Woosley2020}. Allowing for a natal kick makes more massive progenitors compatible with the observed orbit. For example, a pre-supernova mass of $11.44\,M_\odot$ produces a $2.23\,M_\odot$ neutron star in these models, and a suitably directed kick of about $60\,\mathrm{km\,s^{-1}}$ can reproduce G8707's orbit. To examine the preceding evolution, we use 169 massive-star evolutionary tracks from \citet{Klencki2021}, using the common-envelope energy formalism and stripped-star wind prescriptions. Two related challenges arise. First, the extreme mass ratio between the neutron star progenitor and its low-mass stellar companion makes envelope ejection difficult. Second, donors with more favorable envelope-ejection conditions tend to be at advanced evolutionary stages, leaving insufficient time for their stripped cores to lose the required mass through winds. Thus, while the supernova dynamics permits the observed orbit, the preceding binary evolution must simultaneously satisfy constraints on envelope stripping, survival of the low-mass companion, and the mass and orbit at core collapse. G8707 thus presents a challenging test of massive neutron star binary formation models.

Astrometry and RVs cannot distinguish a neutron star from an equally massive black hole, but the companion mass is well below typical black hole masses in X-ray binaries \citep{Ozel2010,Farr2011}. Core-collapse models permit such low-mass black holes through fallback accretion but predict them to be rare \citep{Ertl2020}. The dynamical mass, flux constraints, and evolutionary analysis favor a single massive neutron star, although a close double WD or low-mass black hole cannot be ruled out.

\section{Discussion and Conclusions}
\label{sec:discussion}

\begin{figure}[!t]
\centering
\includegraphics[width=\columnwidth]{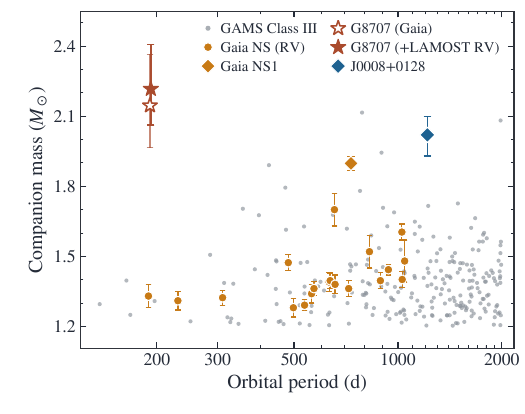}
\caption{Comparison of G8707 with previously reported Gaia neutron star candidates in the orbital period--companion mass plane. Gray points show the GAMS Class III neutron star candidates \citep{Shahaf2026}, and orange circles show Gaia neutron star candidates with follow-up RV observations \citep{ElBadry2024}. The orange and blue diamonds denote Gaia NS1 \citep{ElBadry2024NS1} and J0008$+$0128 \citep{Zhao2026b}, respectively. For J0008$+$0128, we adopt the revised companion mass derived from Gaia DR4 data following the recent discussion of its mass estimate \citep{Stevenson2026,Zhao2026c}. The open and filled stars indicate the joint solutions for G8707 using Gaia data alone and additionally including the LAMOST RV, respectively.}
\label{fig:g8707-period-mass}
\end{figure}

We identify G8707 from Gaia DR4 NSS solutions as a massive neutron star candidate: a $\simeq0.92\,M_\odot$ star near the main-sequence turnoff and an unseen companion with a dynamical mass of $2.22^{+0.19}_{-0.16}\,M_\odot$ under the dark-companion assumption. All observational combinations and robustness tests yield median companion masses above $2\,M_\odot$. The dynamical mass, flux constraints, and evolutionary analysis favor a single massive neutron star.

G8707 occupies a sparsely populated region of the mass--period plane of Gaia neutron star candidates (Figure~\ref{fig:g8707-period-mass}). Companion masses of systems with similar periods cluster near $1.3\,M_\odot$, whereas other high-mass candidates, such as Gaia NS1 and J0008$+$0128, have substantially longer orbital periods. G8707 stands out for its high companion mass, a period of only about 192\,days, and an eccentricity of 0.56. If its neutron star nature is confirmed, G8707 will help probe the formation and survival of massive neutron stars in relatively tight, eccentric binaries. Its high companion mass and compact orbit impose simultaneous constraints on progenitor envelope stripping, survival of the low-mass stellar companion, and core collapse. Unlike recycled millisecond pulsars, G8707 offers a potential window on massive neutron stars that may not have gained substantial mass through accretion, and hence on their birth masses.

High-resolution spectroscopy can improve atmospheric parameters and abundances, refining primary mass and evolutionary state constraints. Detailed abundances and projected rotation may reveal past mass transfer or supernova ejecta pollution, providing independent clues to the formation history. The nine Gaia RVs and one LAMOST RV provide uneven phase coverage, with particularly sparse sampling of the negative-RV portion of the orbit. High-precision RVs near periastron and at poorly sampled phases would better constrain the semiamplitude and eccentricity. A more complete RV curve would provide an independent test of the Gaia astrometric orbit, improve the precision and reliability of the dynamical mass, and help establish the companion's nature. If G8707 is confirmed to host a massive neutron star, its mass will constrain the dense-matter EOS; its high companion mass, low visible-star mass, and compact, eccentric orbit will inform studies of massive neutron star birth masses, core collapse, and binary formation.

\begingroup
\let\internallinenumbers\relax
\begin{acknowledgments}

This work is supported by the National Key R\&D Program of China (Grant No. 2022YFF0503304), the National Natural Science Foundation of China (Grant Nos. 12373002, 12220101003, 12233011).

This work has made use of data from the European Space Agency (ESA) mission Gaia, processed by the Gaia Data Processing and Analysis Consortium (DPAC). Funding for DPAC has been provided by national institutions, in particular the institutions participating in the Gaia Multilateral Agreement.

This work is based on data from the Large Sky Area Multi-Object Fiber Spectroscopic Telescope (LAMOST; Guo Shou Jing Telescope; \url{https://cstr.cn/31118.02.LAMOST}), a national major scientific facility operated and managed by the National Astronomical Observatories of the Chinese Academy of Sciences.

This publication makes use of data products from the Two Micron All Sky Survey (2MASS), which is a joint project of the University of Massachusetts and the Infrared Processing and Analysis Center/California Institute of Technology, funded by the National Aeronautics and Space Administration and the National Science Foundation.
\end{acknowledgments}
\endgroup

\clearpage
\appendix

\section{Robustness of the Orbital Solution}
\label{app:robustness}

We test the sensitivity of the dynamical mass and orbit to the data in three ways: fitting Gaia epoch astrometry, stellar photometry, and spectroscopic iron abundance without RVs to test astrometric mass constraints; Gaia RV leave-one-out (LOO) fits to assess individual RVs; and bootstrap resampling of Gaia astrometric transits followed by joint fits with RVs to assess astrometric sampling. All tests retain the fiducial stellar models and other priors.

\begin{table}[t]
\centering
\caption{Companion Masses and Key Orbital Parameters from Different Fits}
\label{tab:orbital_robustness}
\footnotesize
\renewcommand{\arraystretch}{1.25}
\setlength{\tabcolsep}{1pt}
\begin{tabular*}{\columnwidth}{@{\extracolsep{\fill}}lcccc@{}}
\toprule
Model & $M_2$ ($M_\odot$) & $e$ & $i$ (deg) & $a_1$ (AU)\\
\midrule
No RV & $2.082^{+0.359}_{-0.207}$ & $0.643^{+0.098}_{-0.111}$ & $44.20^{+5.17}_{-5.64}$ & $0.650^{+0.055}_{-0.036}$\\
Gaia RV & $2.146^{+0.219}_{-0.181}$ & $0.678^{+0.050}_{-0.066}$ & $42.31^{+4.61}_{-4.96}$ & $0.660^{+0.034}_{-0.030}$\\
\shortstack[l]{Gaia +\\LAMOST RV} & $2.217^{+0.189}_{-0.155}$ & $0.562^{+0.063}_{-0.064}$ & $50.87^{+2.53}_{-2.55}$ & $0.674^{+0.029}_{-0.025}$\\
\shortstack[l]{Gaia RV\\LOO} & $2.144^{+0.163}_{-0.139}$ & $0.531^{+0.061}_{-0.064}$ & $51.22^{+2.58}_{-2.59}$ & $0.662^{+0.026}_{-0.023}$\\
\shortstack[l]{AL bootstrap\\+ RV} & $2.250^{+0.220}_{-0.138}$ & $0.581^{+0.040}_{-0.037}$ & $50.83^{+1.93}_{-1.82}$ & $0.682^{+0.033}_{-0.022}$\\
\bottomrule
\end{tabular*}
\par\smallskip
\parbox{\columnwidth}{\footnotesize \textit{Note.} Values are medians of the corresponding parameter distributions, with upper and lower uncertainties given by the offsets of the 84th and 16th percentiles from the median. All fits include the stellar photometry and spectroscopic iron abundance and assume negligible companion light. The quantity $a_1$ is the physical semimajor axis of the visible primary's orbit about the system barycenter.}
\end{table}

Table~\ref{tab:orbital_robustness} summarizes these fits. Without RVs, $M_2=2.082^{+0.359}_{-0.207}\,M_\odot$, consistent with the fiducial solution within the uncertainties: astrometry and the primary mass constraint alone support a high-mass dark companion. The Gaia RV LOO and astrometric bootstrap tests give $2.144^{+0.163}_{-0.139}\,M_\odot$ and $2.250^{+0.220}_{-0.138}\,M_\odot$, respectively, with median masses differing by less than 4\% from the fiducial median.

Median companion masses span $2.08$--$2.25\,M_\odot$, with substantially overlapping 68\% intervals. Eccentricity and inclination are more sensitive to RV selection than the primary's physical semimajor axis and companion mass. Under the dark-companion assumption and adopted stellar models, the high mass is therefore not driven by individual RVs or astrometric sampling.

\section{Joint Posterior Distributions}
\label{app:posterior}

\begin{figure*}[!t]
\centering
\includegraphics[width=\textwidth,height=0.85\textheight,keepaspectratio]{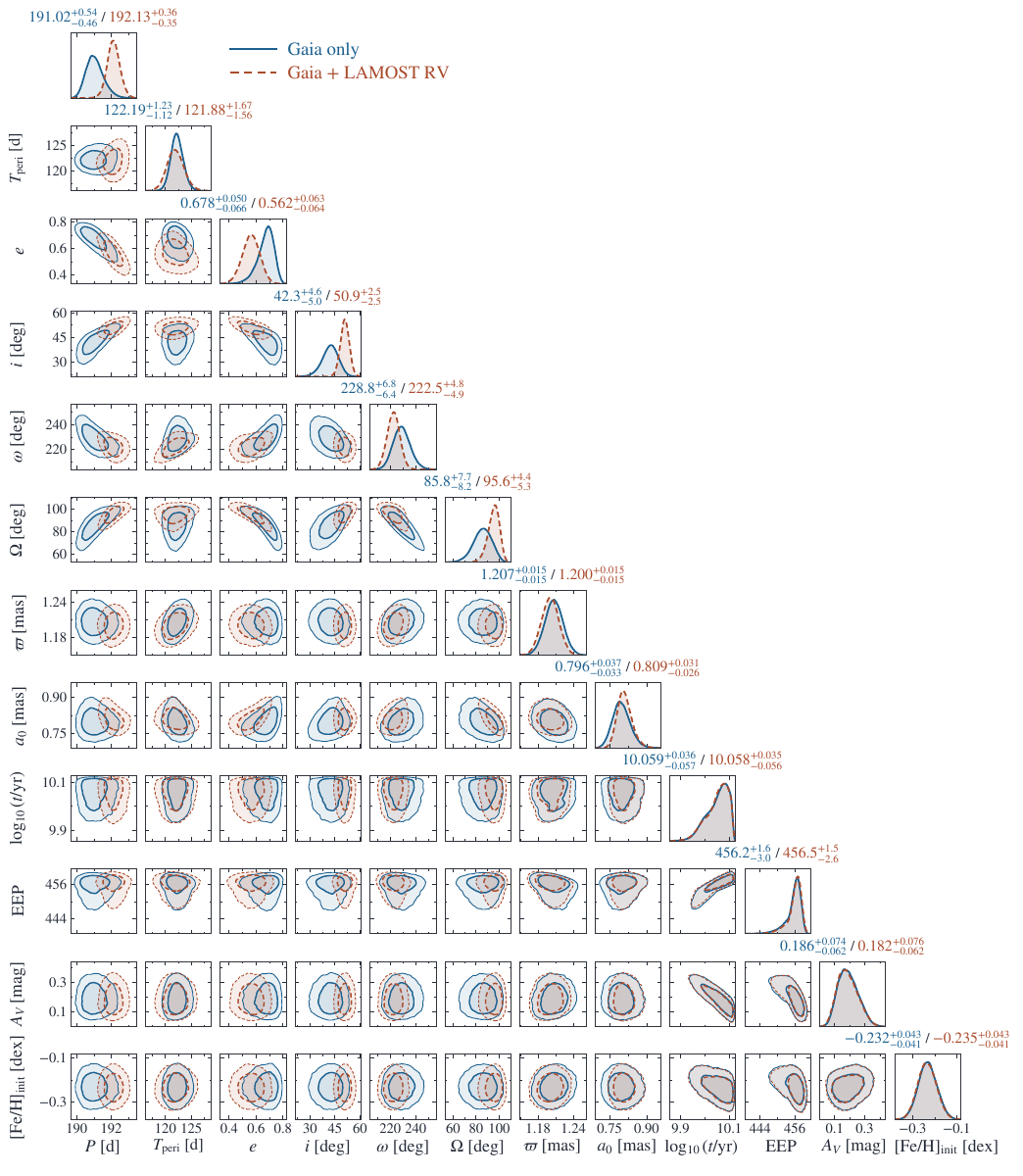}
\caption{Joint posterior distributions of 12 orbital and stellar parameters under the dark-companion model. Blue solid lines denote the joint fit of Gaia astrometry and Gaia RVs, and red dashed lines denote the fit additionally including the LAMOST RV. The diagonal panels show the one-dimensional marginal posteriors, and the off-diagonal panels show the two-dimensional marginal posteriors, with contours enclosing 68\% and 95\% of the posterior probability. The values above each diagonal panel give the posterior medians and the offsets of the 16th and 84th percentiles. The periastron epoch $T_p$ is measured relative to J2017.5 (TCB), and $\Omega$ is wrapped to $[0,360^\circ)$.}
\label{fig:g8707-posterior}
\end{figure*}

Figure~\ref{fig:g8707-posterior} compares joint stellar and orbital posteriors for the dark-companion fits with and without LAMOST RV, using identical stellar data, models, and priors. Eccentricity and inclination change noticeably, but the high companion mass is relatively insensitive to the additional RV.

\clearpage
\bibliographystyle{aasjournal}
\bibliography{sample}

\end{document}